# A neuromorphic attrition model incorporating nonvolatile memory and quantum effects for autonomous-adaptive forecasting in large-scale networked environments

**Authors:** Osama M. Nayfeh, Ph.D.[1†], Hussam Hallak[2], Phuong Nguyen[2], Timothy Trammel, Ph.D.[2]

**Affiliations:** [1] Basic and Applied Research Division
Cyber/Science and Technology Department,
[2] Command and Control Department

Naval Information Warfare Center (NIWC) Pacific

Naval Base Point Loma, San Diego, CA 92152 USA

†**Corresponding author:** osama.m.nayfeh.civ@us.navy.mil, (619) 553-2770

# Abstract:

We design and derive a neuromorphic attrition model that incorporates a non-volatile and synaptic memory to the coupled set of differential equations that tracks the time evolution of the blue and red team strengths using Lanchester equations as a starting point for the design. The effectiveness of this approach is visible from its adaptivity and memory hysteresis. We also integrate analogous capability with neural firing, that provides a necessary spike in strength when a certain threshold is crossed. We test the model, using symmetric and asymmetric gaussian functions that describe special gain or loss actions and for some relevant scenarios that highlight the neuromorphic model’s strength in providing the ability to intelligently adjust in real time the team’s parameters to increase the likelihood of victory. The analysis shows the effectiveness through the observable memory hysteresis; as well as the ability for the model to adjust effectively- for non-equilibrium scenarios where there are strong and transient injections. We also expand the model to consider multiple interacting network nodes; where resources are sharable between allied groups and where drift and diffusion is possible- thus increasing the likelihood of success simultaneously at two or more nodes of the network with continuity and conservation of strength. Finally, we upgrade and advance the model with a quantum mechanical description that’s suitable in describing the necessary information centric parameters that are spread across the network, i.e. information effects, and where a measure of coherence across the entire network provides direct feedback to the neuromorphic description, thus providing a quantum-neuromorphic model that is able to adjust in real time and providing for collective resilience against unexpected events. This advance is critical for predictive analytics of complex and modern scenarios.

# Introduction and Motivation:

Modern great power competition scenarios, and those that integrate autonomous technologies and special dramatic effects, provide a new paradigm versus more conventional prior campaigns *(1-3)*. The Lanchester dynamical formalism that was established around a century ago provided exceptional capability to model major aspects of military forecasting scenarios *(4-5)*. More recently, there have been advancements to incorporate various effects and apply them to novel scenarios such as in the cyber or electronic warfare domains *(6-7)*, as well as applications during peace time in healthcare and financial systems *(8-20)*. However, there is a lack of attention given to upgrading the formalism to provide for neuromorphic features that enable autonomous and adaptive modification of the trajectories (21-23) that track emerging actions and unexpected special effects. Neuromorphic approaches provide a dynamical memory state variable for feedback and neural spiking processes ensure a way to enable immediate injection of capability. In this study, we take inspiration from neural processing and design a special neural intelligence function that represents physically a synaptic non-volatile memory (NeWs) where the synaptic weight is adjusted dynamically from the time evolution of the ratio of the blue and red team strengths and is directly coupled to the core equations in order to provide adaptive feedback control and enable a real time adjustment to increase the likelihood of victory of the respective team. We also include a spiking/surge process that’s able to inject capability when a certain threshold is crossed, inspired by neuron activation spiking processes. The net result is the ability to autonomously adapt the trajectory across the full-time duration and provide a path for increased likelihood of victory. Modern scenarios also require incorporating in the design ways to capture electronic and information effects that differ from material and logistic types of actions and we consider here the integration of quantum effects in the neuromorphic description through direct feedback coupling of a quantum master equation that impacts directly on the collective network behavior.

## Neuromorphic attrition model with integrated synaptic non-volatile memory:

We designed one and two-sided Gaussian functions as a means of capturing either sudden or gradual gains or losses. The functions provide continuous operation. Symmetric actions:

$$Special_{symmetric}(t) = \pm Strength \cdot \left(\frac{t-time_of_action}{action_duration_parameter}\right) e^{-\frac{(t-event_time)^2}{action_duration_eff}} \qquad (1)$$

where the function is tailored so its derivative is a gaussian, and for asymmetric, i.e. is one-sided:

$$Special_{assymetric} = \pm\, Strength \cdot e^{-\frac{(t-t_action_blue)^2}{action_duration_eff}} \qquad (2)$$

Where *time-of-action* represents the timing of the special action, and *action_duration_eff,* the effective duration. The non-linear synaptic function is expressed as a non-linear differential equation considering (i) the ratios of the Red(t) and Blue(t) strengths, and (ii) an adjustable non-volatility $\lambda$, (iii) parameters for non-linearity $\gamma$ and $\mu$, (iv) offsets $\varepsilon_r$ and $\varepsilon_b$, along with (v) the initial conditions *Red*(t=0), *Blue*(t=0) and NeWs(t=0) inputted into the differential equation solver.

The neural intelligence function is therefore: $\frac{dNeWs(t)}{dt} = h\left(\frac{Blue(t)^{\gamma}+\varepsilon_r}{Red(t)^{\mu}+\varepsilon_b}\right) - \lambda \cdot NeWs(t)$ (3) and synaptic memory from the integrated ratio across the time course: $NeWs_0 + \int_0^t \frac{dNeWs(t)}{dt}$ (4).

The upgraded Lanchester equations incorporating NeWs(t) and special actions for blue and red:

$$\frac{dBlue}{dt} = -NeWs_blue(t)^n - \beta \cdot Red_strength(t)^m - \sum_{j=0}^{N} Special_Actions_blue_j(t) \qquad (5)$$

$$\frac{dRed}{dt} = -NeWs_red(t)^n - \alpha \cdot Blue_Strength(t)^m - \sum_{k=0}^{N} Special_Actions_red_k(t) \qquad (6)$$

Where $\beta$ and $\alpha$ are the baseline effectiveness of the red and blue teams, and the summation enables multiple special action events using equations 1-2. This non-linear model, as presented, is in accordance with the Lanchester square law *(1)*, and we readily consider also the linear law with the minor modification of including the product terms: $Blue_strength(t) \cdot Red_strength(t)$.

$$\frac{dBlue(t)}{dt} = -NeWs_blue(t)^n - \beta \cdot Blue_strength(t) \cdot Red_strength(t) - \sum_{j=0}^{N} Special_Actions_blue_j(t) \qquad (7)$$

$$\frac{dRed(t)}{dt} = -NeWs_Red(t)^n - \alpha \cdot Red_strength(t) \cdot Blue_strength(t) - \sum_{k=0}^{N} Special_Actions_red_k(t) \qquad (8)$$

## Tests of our Neuromorphic attrition model with varying parameters:

Our model is implemented in python using advanced math libraries and the SciPy numerical differential equation solver. Json parameter files are used to input and output necessary parameters. We include a neural inspired spiking/cognitive capability that triggers during a scenario and consider cases where if $\frac{Blue(t)}{Red(t)} < threshold$, then the neural function while maintaining its memory, has dramatic and sudden spiking increase $Strength_spike + NeWs(t)$.

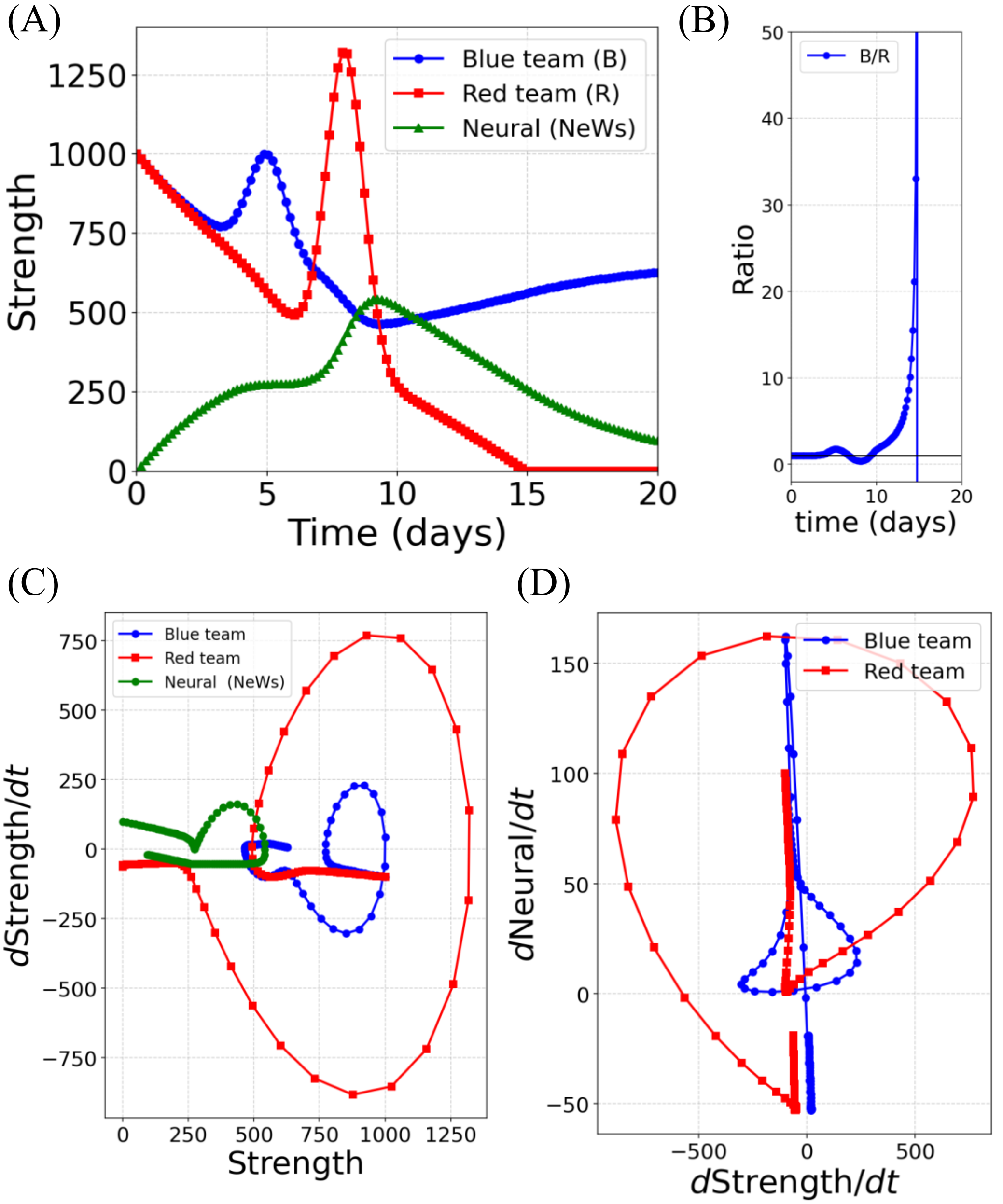

**Figure 1:** (A) Scenario with symmetric and strong special actions performed by both blue and Red and the utility of the neural function. (B) Ratio of blue to red as a function of time. (C) Time dependence of trajectories vs. their derivatives and (D) phase plane showing the hysteresis as a function of the neural function that enables proper adaptation for blue’s victory.

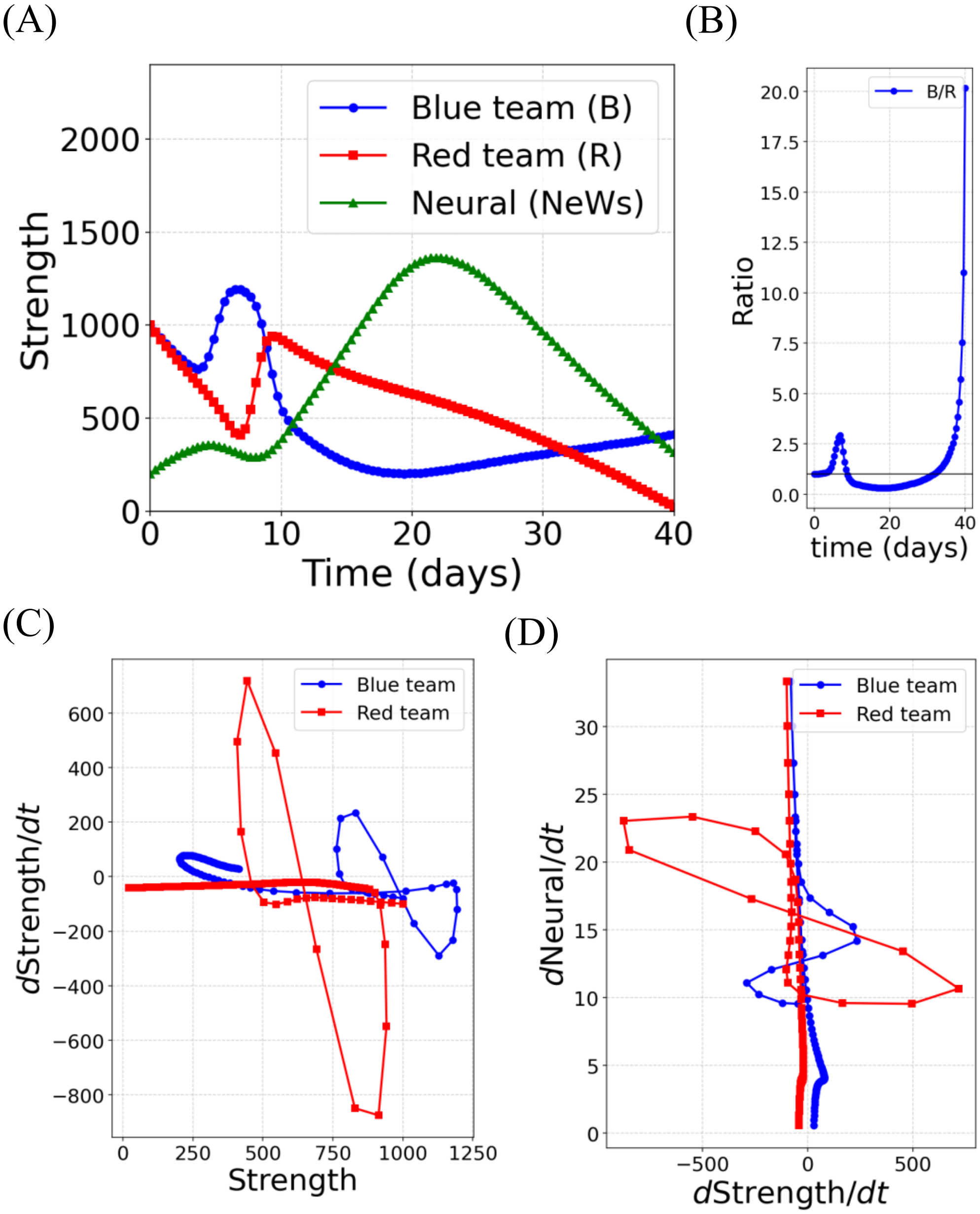

**Figure 2:** (A) Scenario with asymmetric special actions performed by both blue and red, where the neural function in green results in a proper adaptive response in order to achieve success. (B) Ratio of blue to red as a function of time. (C) Time dependence of trajectories vs. their derivatives with visible hysteresis due to the memory process and (D) Phase plane showing the hysteresis as a function of the neural function that enables blue’s victory.

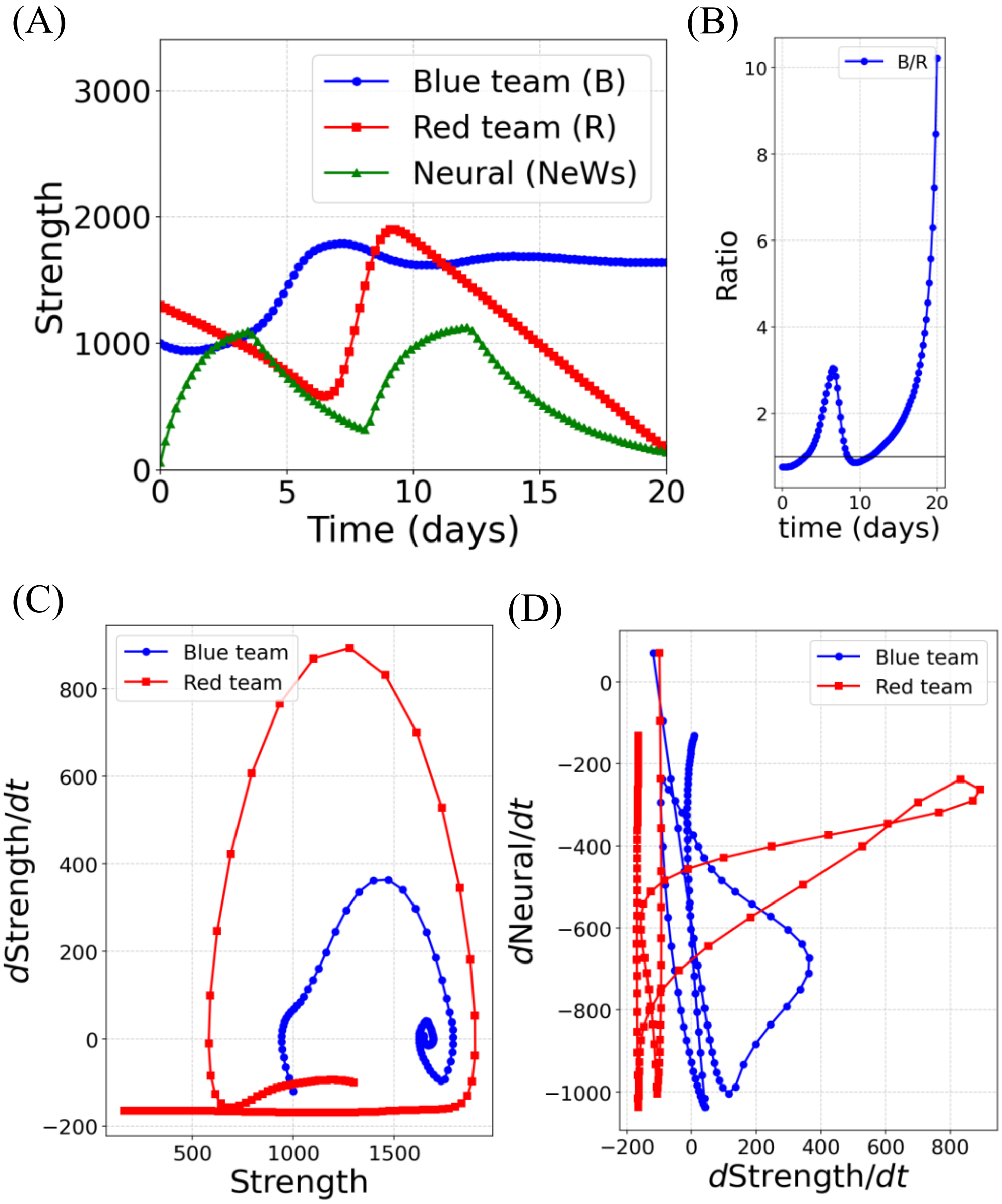

**Figure 3:** (A) Further scenario with asymmetric special actions performed by both blue and red with the integration of neural spiking/surging processes functional on the ratio of blue to red- in addition to the synaptic memory. (B) Time dependence of ratios of the trajectories showing the proper intervention of the neural function. (C-D) Phase plane plots showing the details on the how the trajectories adapt and adjust their response enabling blue’s victory.

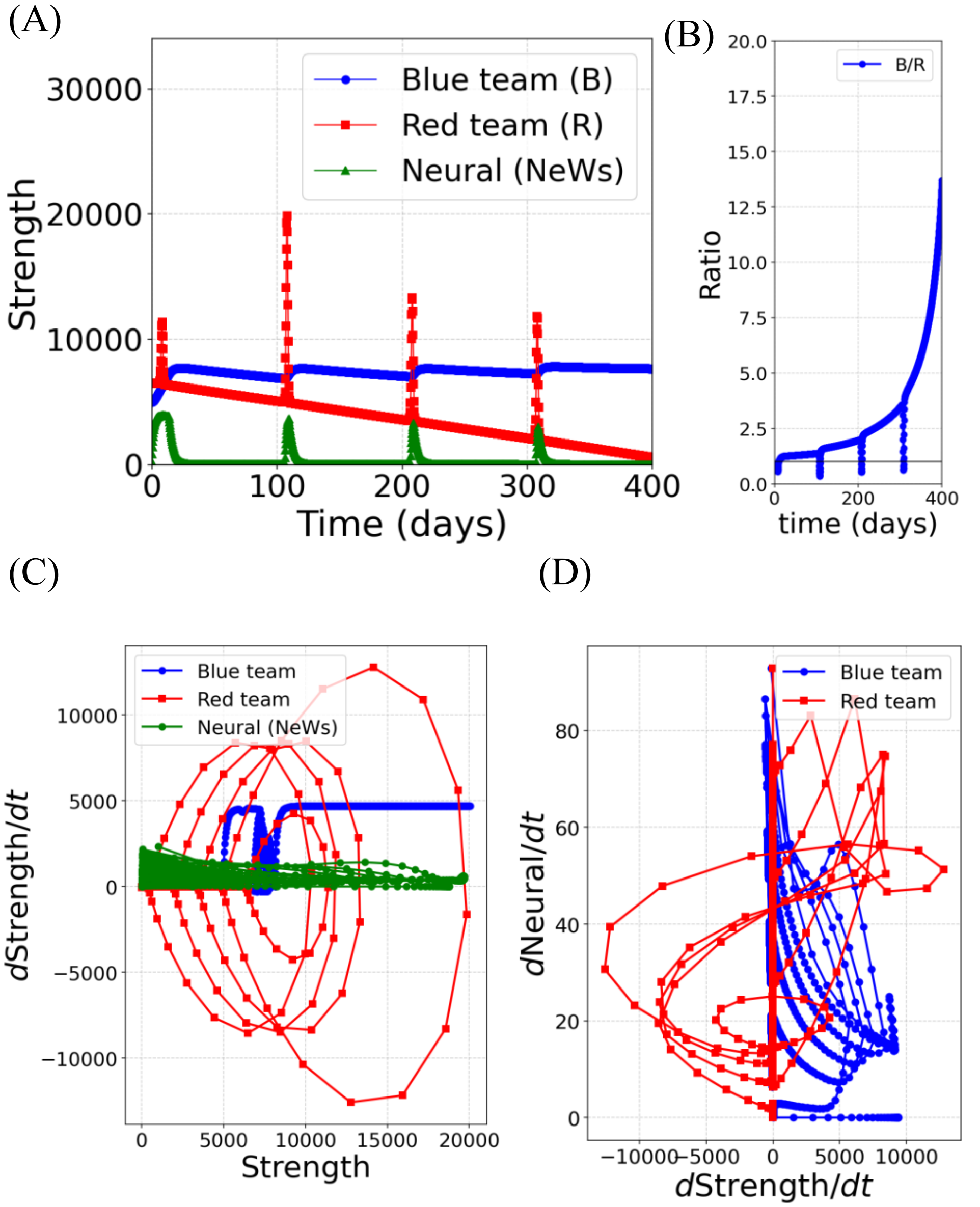

**Figure 4:** (A) Advanced scenario with the integration of the neural spiking process treating multiple sharp special actions by the red team and showing how our neuromorphic model can autonomously respond by adjusting to these multiple special events of great strength over a long course of duration spanning hundreds of days. (B) Ratios of blue to red over the course of the longtime duration and (C-D) phase plane trajectories the details of how the model’s non-linear parameters utilize complex patterns to ensure decisive victory with four special events.

Figure 1 shows a scenario (I) where symmetric special actions are performed by both blue and red. As shown in Figure 1A, the strength of the action by the blue team is weaker than the red, and earlier. After the red team’s significant action, the response of the NeWs function is very clear. The coupled action subsequently enables the blue team to rapidly respond, ensuring their victory as depicted in Figure 1B, that shows the ratios of blue to red i.e. B/R for the course of duration.

In Figure 1C, the memory nature is visible from the hysteresis plots of $\frac{dBlue(t)}{dt}$ vs. Blue(t) and $\frac{dRed(t)}{dt}$ vs. Red(t) and Figure 1D, demonstrates the effectiveness of the neural function in the phase plane plot and its impact. Next, scenario (II) where asymmetric actions are performed that combine gains and losses as shown in Figure 2. Figure 2A shows the trajectories for blue and red and the neural function enabling a blue victory and red dissipating to a minimum, and Figure 2B the ratios of blue to red where in this case there are instances where either blue or red are in the lead. Figure 2(C-D) shows the phase plane trajectory plots with visible memory hysteresis and a strong correlation with the neural function is apparent. Next a scenario (III), that incorporates a spiking/surge capability is evaluated for a short-time duration. Figure 3A shows the trajectories of blue and red as well as the sustaining neural intelligence function that undergoes two spiking events as shown in green and that decay in accordance with the level of non-volatility. Figure 3B shows the ratios of blue to red where the incorporation of the spiking capability enables a more decisive response, enabling a blue victory and Figure 3(C-D), the memory hysteresis and correlation to the neural function are evident in the phase plane plot. Scenario (IV) as shown in the results of Figure 4(A-B) is a combined test of the spiking/surge function extending it for a significantly longer duration and where multiple special actions by the red team are occurring. In all cases, the functionality and effectiveness is apparent, and the dynamics of NeWs(t) are readily correlated to the ratios of blue to red as shown in the phase plane plots in Figure 4(C-D), where the continuous operation of the neural function acts effectively on the adaptive autonomous response to ensure victory. The model’s effectiveness enables blue’s victory in this case, where sustained and responsive actions are performed and supported to overcome several events of red overtaking blue’s strength at varying points in time.

## Adaptivity and autonomy during nonequilibrium conditions and networking:

It’s important to evaluate the model under conditions that are highly non-equilibrium and probe the response in real time *(2,3)*. Such a concept is important and enables proper consideration of economic impacts that translate such transient injections such as policy decisions and catastrophic events. The ability for the model, to assist and adjust in real-time and retain stability is a critical feature. We also consider the impacts of multiple network nodes i.e. scenarios, where we have a division of the blue and red team at two different nodes and where strength is capable of being exchanged to thus increase the likelihood of success at multiple nodes while also retaining conservation. There are several ways that these exchange interactions occur and we consider the type that’s mathematically represented as: $\int_0^t \left[\frac{B2(t)}{R2(t)} + (B_1(t) - B_2(t))\right] dt$, where integrated divisions of strength as well as differences impact the exchange interaction. Figure 5 shows a combined simulation using the model for the case of two coupled nodes and in both weak and highly non-equilibrium conditions where there are multiple sharp transient injections. In this scenario (V) blue is allied with orange, and red with black. The models’ effectiveness is evident by the ability to ensure success for the composite Blue/Orange team over the red/black. Figure 6 presents a scenario (VI) albeit with several asymmetric actions taken by Red/Black and where the neural function in green provides support to both nodes in a continuous manner. Figure 7 is a modified scenario (VII), where the flexibility in the neural functions spiking and cognitive ability provides for a more decisive adaptive-autonomous response in the blue/orange’s strength. Figure 8, scenario (VIII) further demonstrates this flexibility where insertion of integrated and coupled non-linearity and tuning of the nonvolatility of the neural function is performed to refine the cognitive response.

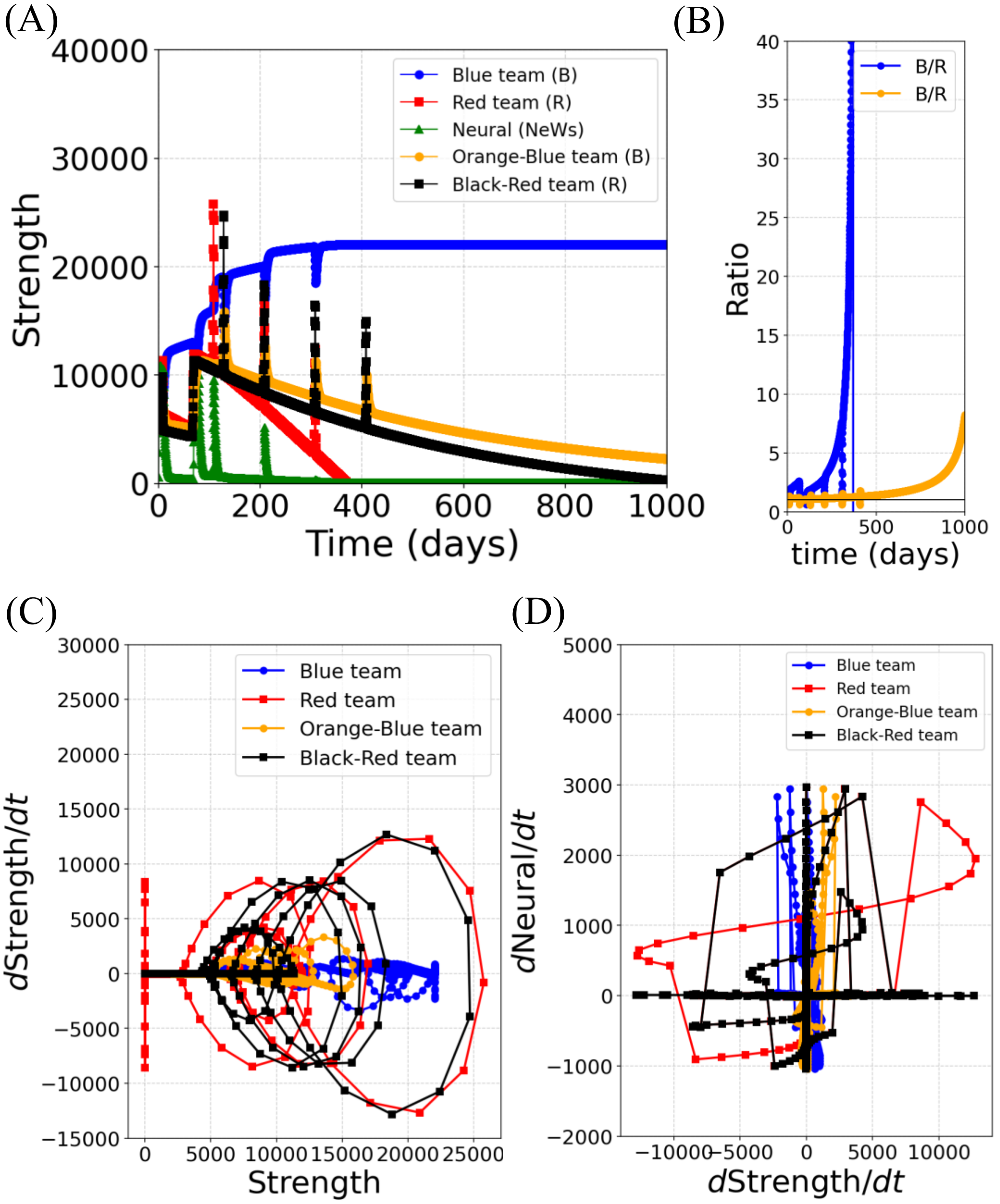

**Figure 5:** Expansion of the model to multiple nodes, i.e. where blue comprises an allied team in ‘orange’ and red allied with ‘black’ at separate nodes where blue and orange are able to exchange resources. (A-B) Time dependence over the course of duration demonstrating both the blue and orange teams victory trajectories and the respective ratios across time. (C-D) Phased plane plots for all teams where the neural function behaves globally at both nodes.

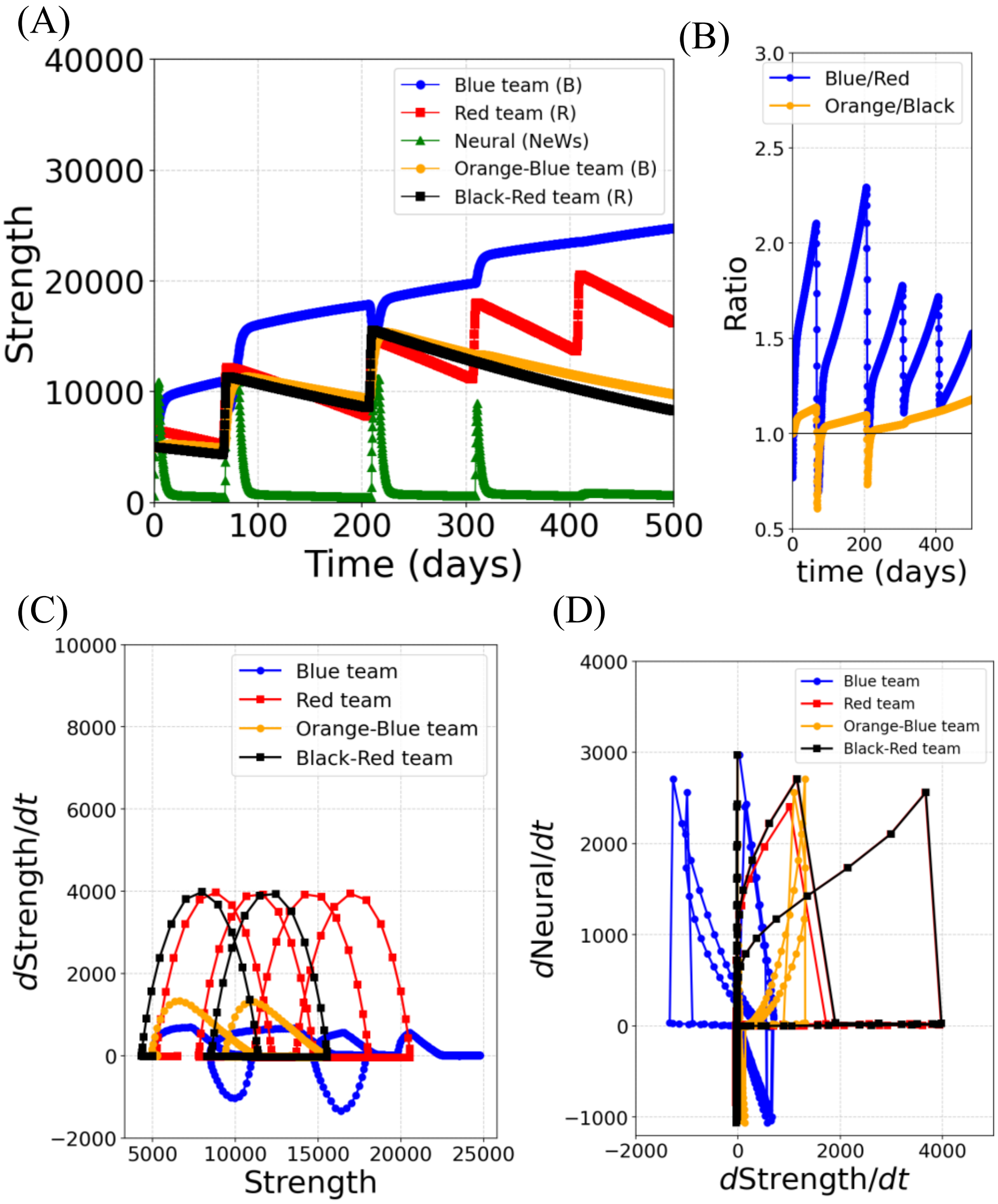

**Figure 6:** (A) The outputs of the model also with multiple nodes and with a complex scenario where the red team and their ally the black team initiates multiple escalating special actions. (B) Ratios of blue to red and also ratios of orange to black across the duration of time where there are several dips where red and black gain advantage over blue and orange but where as shown in the phased plane plot in (C) the neural function combined with the resource sharing enables the blue and orange teams victory trajectories and in (D) phased plane plots integrating the neural function with strong swings accounting for the nonequilibrium nature for all teams where the neural function behaves globally at both nodes.

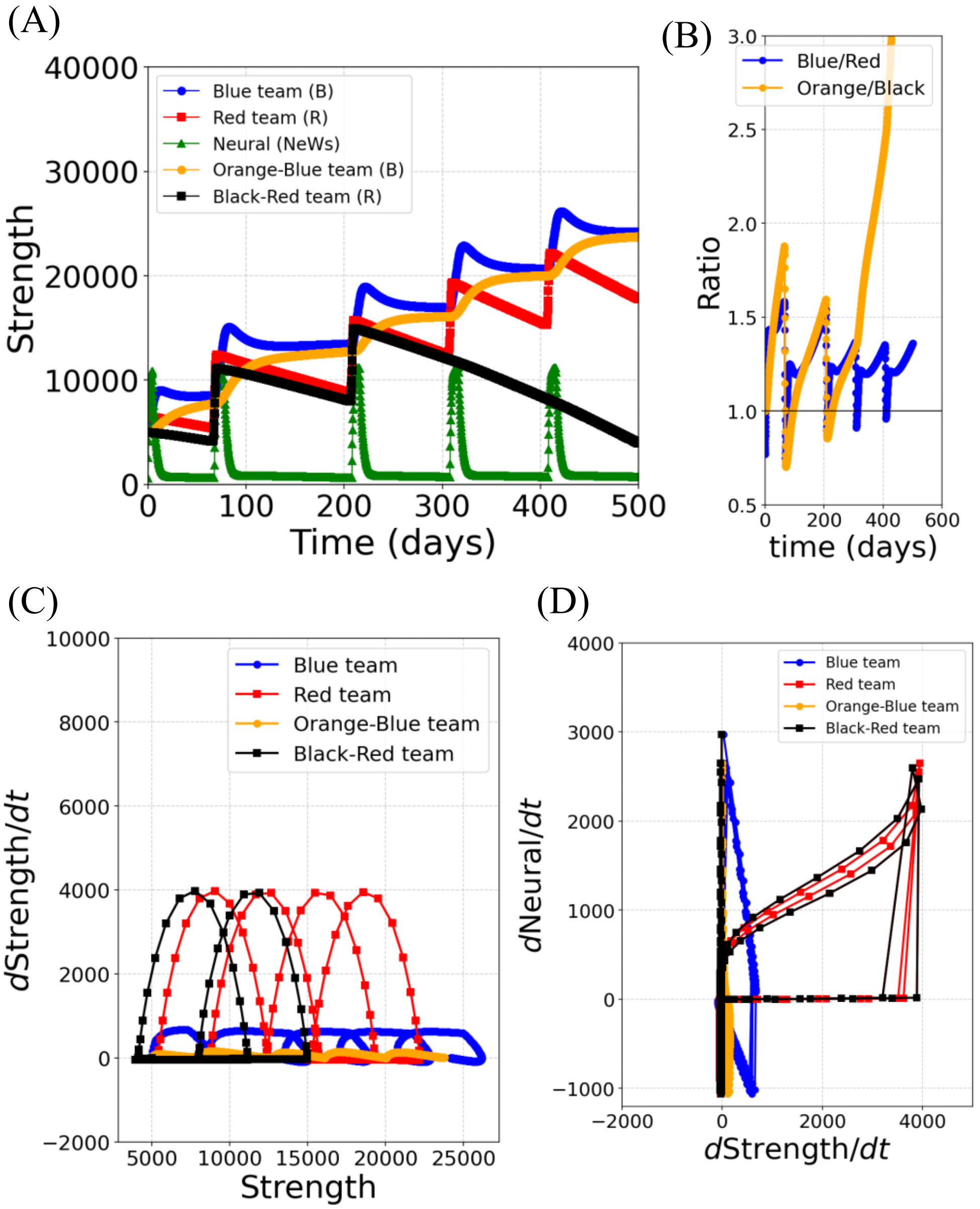

**Figure 7:** Similar situation to Figure 6 but demonstrating now fine tuning of the neural function and resource sharing to enable a quicker result. (A) The outputs as a function of including the blue and orange allies, and red and black allies at both nodes. (B) Ratios of blue to red and also ratios of orange to black across the duration of time. (C-D) Phase plane trajectories where there is resource sharing and influence of the neural function that enables the blue and orange teams’ victories where the action that influences the trajectories is performed at both nodes.

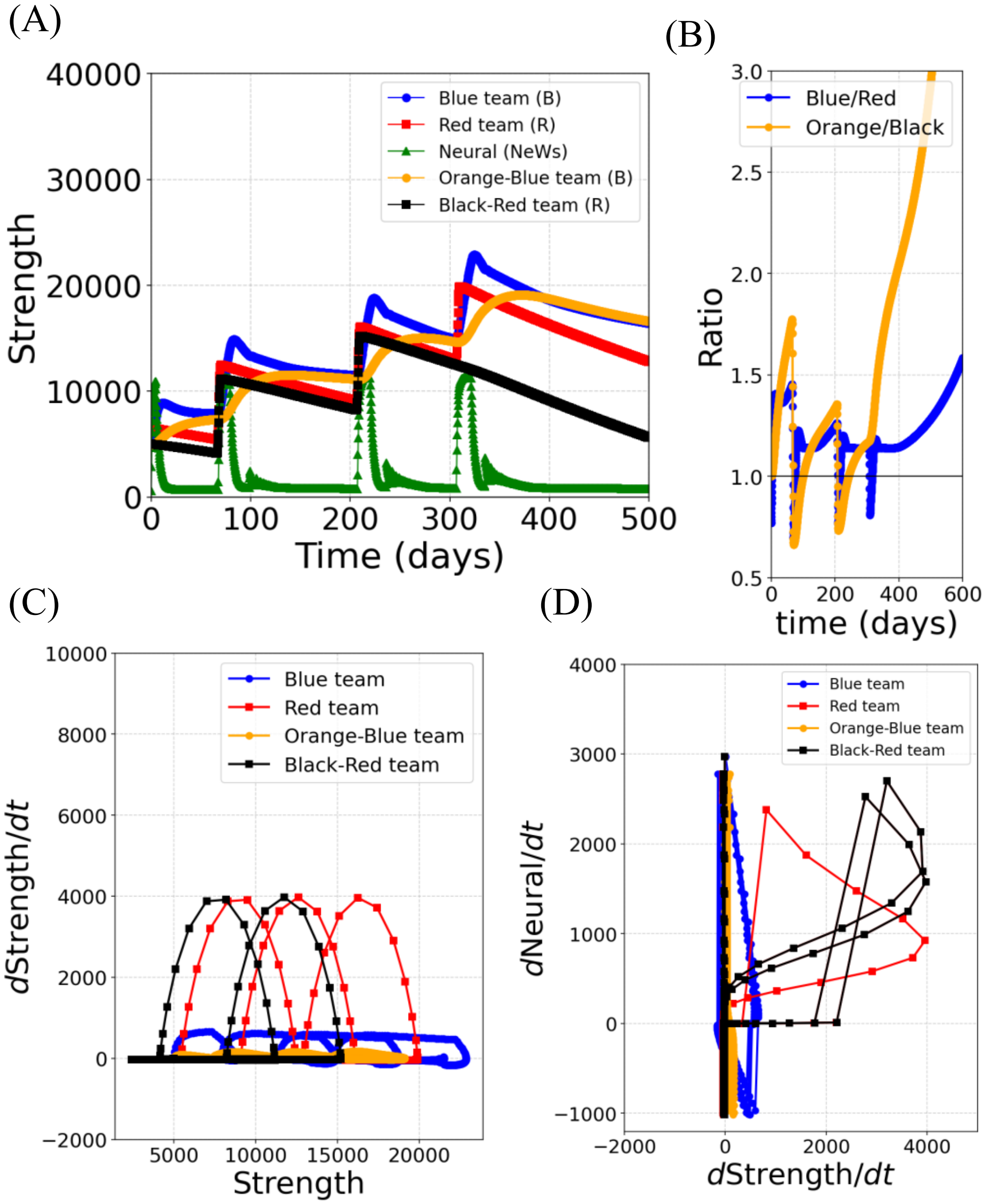

**Figure 8:** An interesting example demonstrates the ability to introduce further non-linearity in the neural models i.e. as shown in green in (A) where such non-linearity and tuning also of the non-volatility of the memory effect can be used to produce an optimal trajectory for adaptive-autonomous victory. (B) The influence of the non-linearity is heavily apparent in the ratio plots and the phase plane dependence in (C-D) for all teams operating at two nodes.

## Expansion to larger-scale networks and inclusion of quantum effect processes:

As an application of our compact model, and in scaling this network model to multiple nodes, we design and express the scaled-up model as a vector of strengths for $N$ nodes and apply the NeWs function as a global control for the group of network nodes as described in Figure 9. Diffusivity is also applied to the scaled network situation *(6)* to consider neighbor interactions similar to the base model that considered 1-2 nodes and is also based on the premise in this case that blue at a specific node is in need of help and a neighboring node can safely offer support i.e. is in a victorious situation. For simplicity, we account for this through the ratios of blue to red as for single nodes. The simulations are then performed self-consistently and are shown for an example in Figure 10(A-C), for 90 nodes highlighting the ability of a global neural function to actively support the reinforcement of strength of the blue team through direct injection of support and also where appropriate the diffusion of strength in either forward or reverse directions. For the example shown, initially the strengths of blue and red i.e. the starting strengths are spread across a range determined by a Gaussian distribution and red administers two events on the timeline with injection of strength, therefore at time t=2d it’s observed that the red units are ahead. With the help of the global NeWs function, that autonomously adapts within the parameter range defined, by time t=10d there is a turnaround with blue taking the lead over red and a complete victory at t=15d.

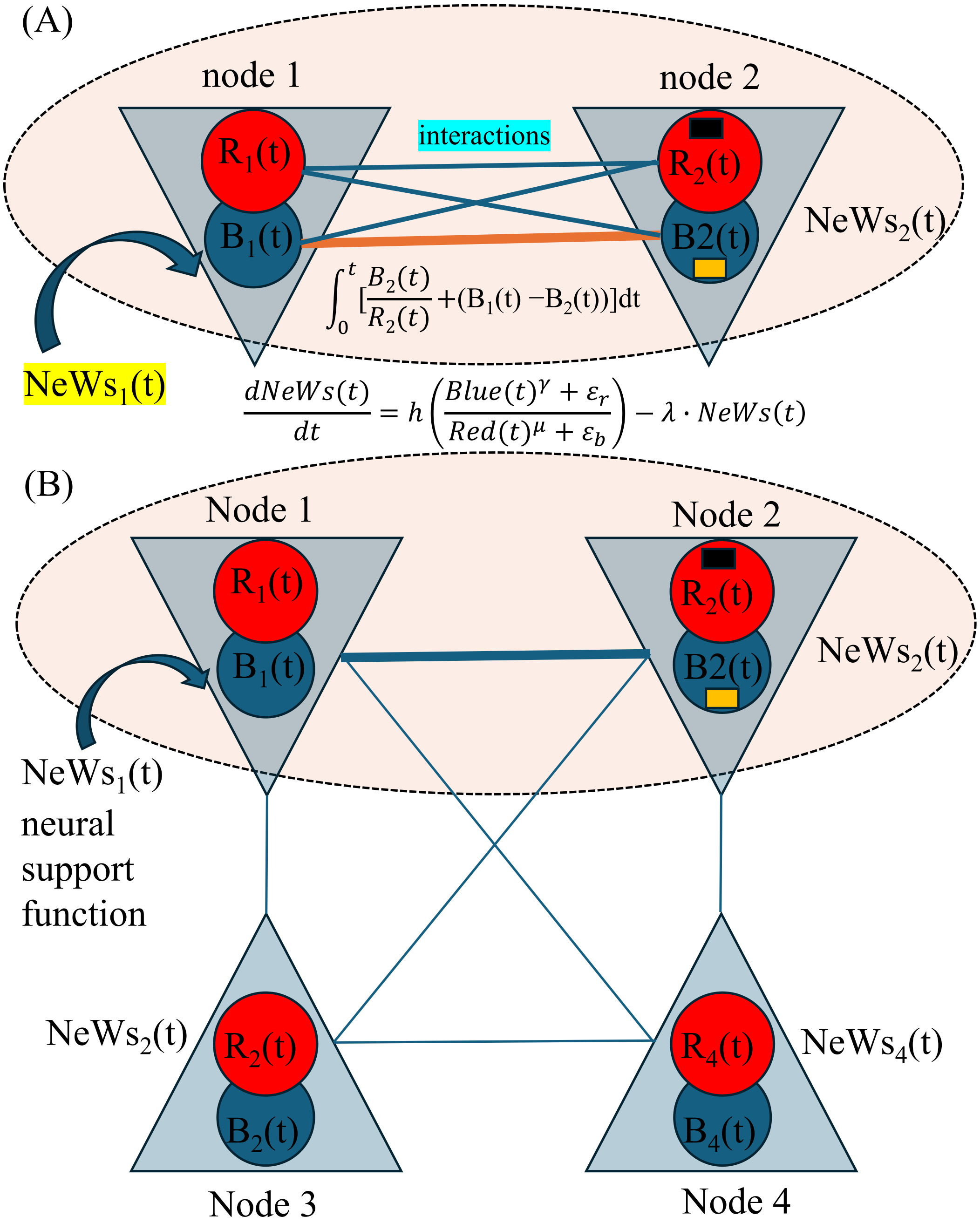

**Figure 9:** Network diagram with interface and architecture explaining how the combination of the neural functions and the exchange interactions between nodes with appropriate balancing of strength is possible in accordance with the mathematical form of the functions and where this network is scalable in one such topology as described in (B) to consider many nodes.

Incorporating elements of a quantum mechanical description is beneficial in order to provide flexibility in the algorithmic nature of the parameter space i.e. to interactively adjust the neural functions responsivity to real events, such as either a degradation or improvement in a team’s ability to respond or to enable reaching a goal more quickly i.e. urgency *(21,22)*. Moreover, it provides a framework to utilize quantum computational resources to solve the network dynamics in an efficient way and provides mathematical tools for representing collective complex network actions beyond that possible with classical expressions. In this approach, we further couple to the system of equations, the quantum master equation and introduce coupling terms that provide direct feedback between the attrition rate equations and the quantum-mechanical mathematical description. This way, quantum mechanical principles are used to describe non-material effects such as information effects or uncertainty in a global treatment across all nodes and in a collective manner. This also enables further development of the mathematical tools to describe network-centric actions using concepts such as coherence and entanglement measures, thus alleviating the need to use large numbers of conditional statements. Leveraging our prior research advances, the time dependent quantum master equation utilized considers qubit state actions and dissipation- and when applying the physics of our experimental quantum-classical neurons *(21-23)* to this system:

$\frac{d\rho(t)}{dt} = -\frac{i}{\hbar}[H(t), \rho] + \gamma_{electronic}(t)\left(\mathcal{L}\rho\mathcal{L}^{\dagger} - \frac{1}{2}\{\mathcal{L}^{\dagger}\mathcal{L}, \rho\}\right)$ including quantum memory (9) and a reduced form $H(t) = J(t) \cdot (\sigma_x \otimes \sigma_x + \sigma_y \otimes \sigma_y)$ (10) where $J(t) = K \cdot \left(\frac{Blue(t)}{a}\right)\left(\frac{NeWs(t)}{b}\right)$ (11)

Where $\gamma_{electronic}(t)$ tracks the special effects functions of the Red team, but in this case provides synchronized electronic effects and $\mathcal{L} = \sigma_z \otimes I$, providing an interaction without eliminating coherence. To provide feedback to Blue(t), the expectation value is taken of $\langle \mathsf{C}(t) \rangle_t = Re\left(Tr(\hat{\mathsf{C}}(t)\rho(t)\right)$ (12) where $\hat{\mathsf{C}}(t) = \sigma_x \otimes \sigma_x$ (13). The upgraded neuromorphic model incorporating these quantum mechanical effects, therefore is expressed as:

$$\frac{dBlue(t)}{dt} = -{NeWs_{blue(t)}}^{n} - \beta \cdot {Red_{strength(t)}}^{m} - \sum_{j=0}^{N} Special_{Actions_{blue\,j}}(t) - \kappa_b \langle \mathsf{C}(t) \rangle_t \quad (14)$$

$$\frac{dRed}{dt} = -{NeWs_{red(t)}}^{n} - \alpha \cdot {Blue_{Strength(t)}}^{m} - \sum_{k=0}^{N} Special_{Actions_{red\,k}}(t) + -\kappa_r \langle \mathsf{C}(t) \rangle_t \quad (15)$$

As an example of the quantum-neuromorphic models’ effectiveness, the operation in scenarios where we have a strong electronic/information effect that uses a quantum mechanical mathematical description and near the start of the course of duration is shown in Figure 11(A) and this demonstrates the ability to consider both material and electronic/information effects in a large-scale scenario of many network nodes operating in an adaptive and autonomous manner. A further example in Figure 11(B) where electronic effects are conducted multiple times by red, and where the adequate feedback to the neural function enables the blue team to achieve victory at all nodes.

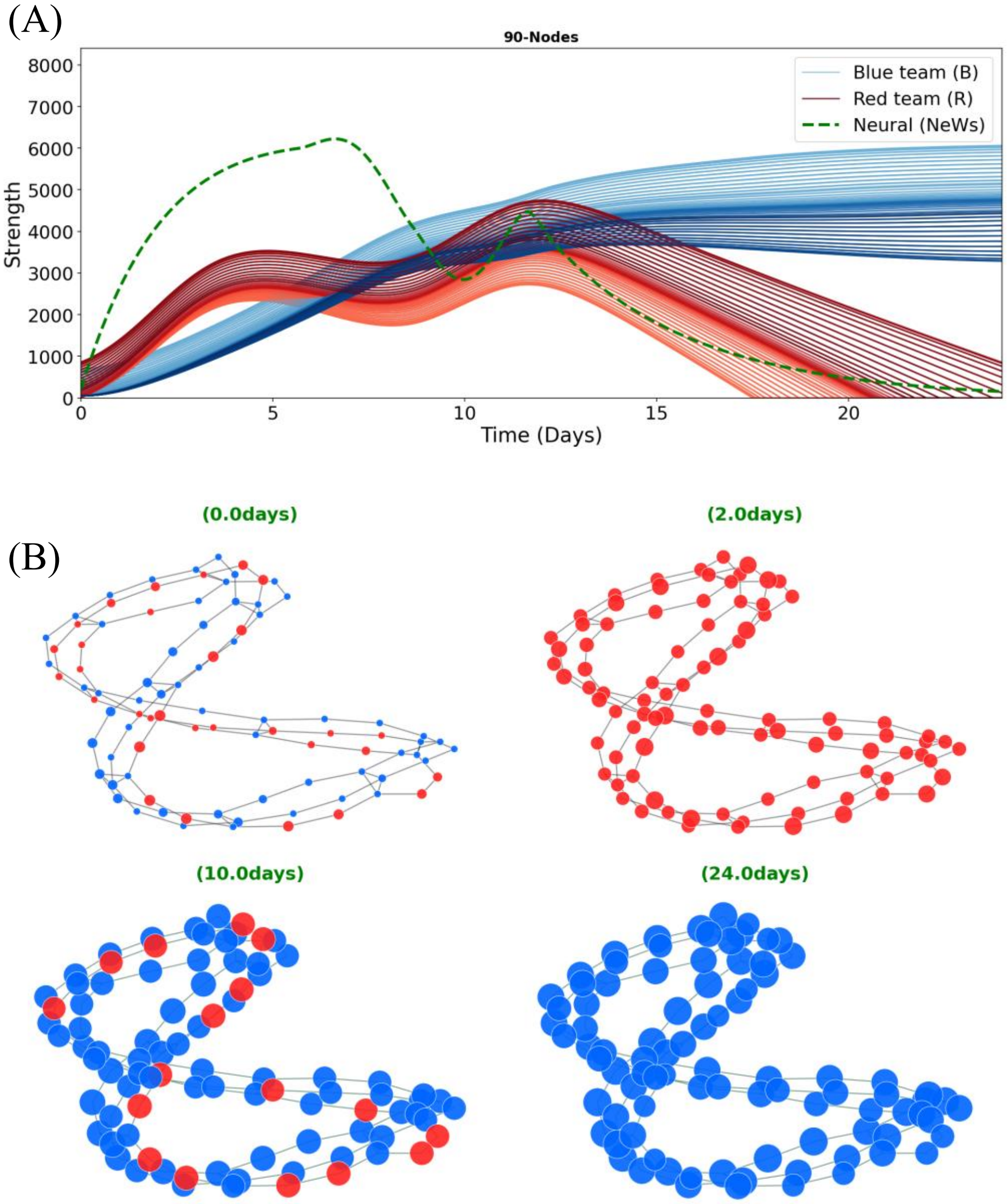

**Figure 10:** (A) An example of scaling of the approach to 90 nodes and the neural function acting globally where at these 90 nodes various blue and red contingents with a range of initial strengths spread with an appropriate functional form all consistently are supporting autonomously with the neural function and strength sharing. (B) Illustration showing the evolution of the blue and red nodes’ dominance at all nodes for several time snap shots showing where at 2 days red takes a significant lead but with the adaptive-autonomous assistance of the green neural function at 10 days and at 24 days is a full blue victory occurs at all nodes.

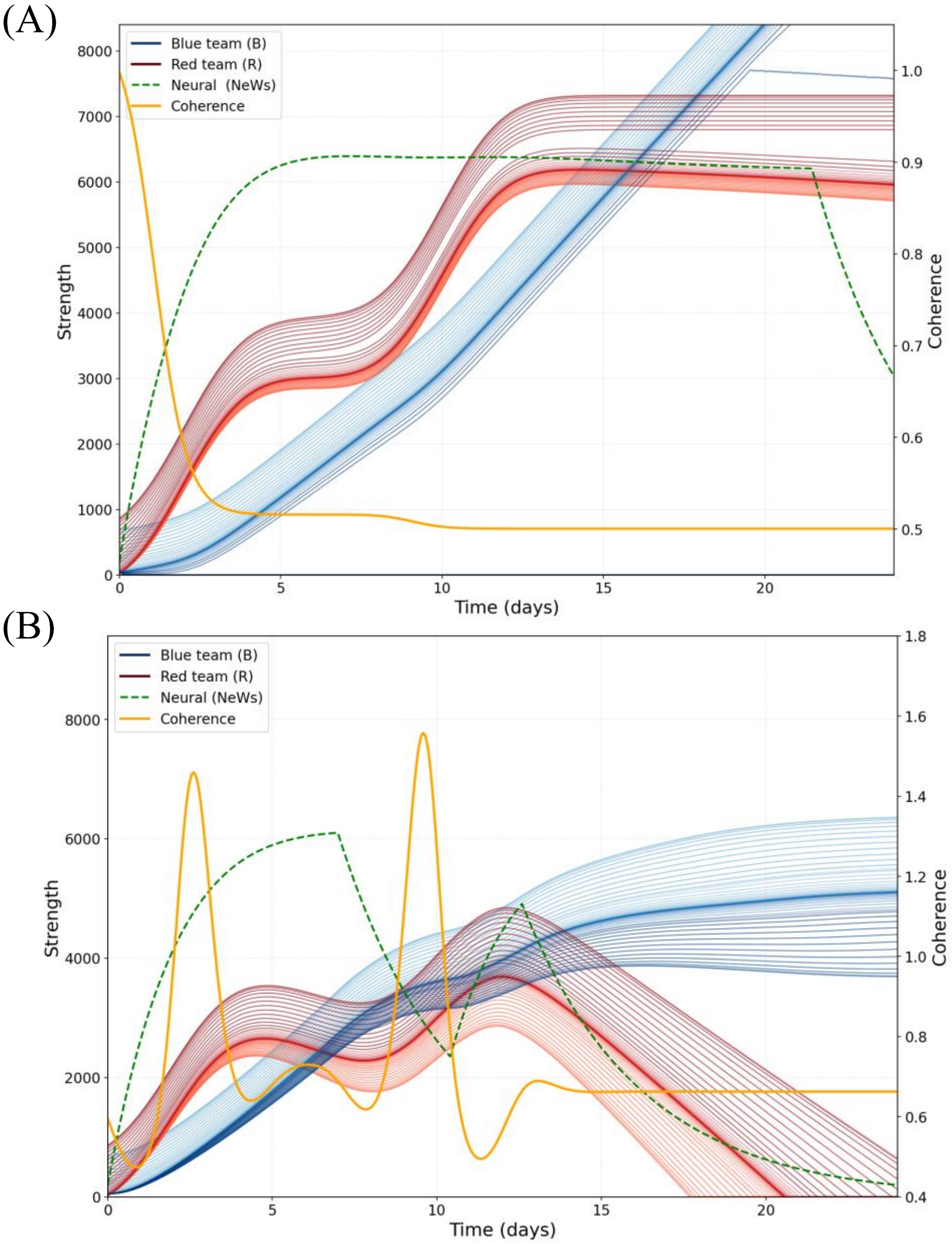

**Figure 11:** (A) The introduction of quantum effects into the model shown in orange where a quantum mechanical mathematical description is incorporated to provide a way for accounting information or electronic effects in addition to material and logistic processes. The quantum description includes self-consistency through direct coupling to the attrition coefficients. (B) Further example of the use of the quantum mechanical description where there are electronic/information effects introduced in orange- synchronized with the red’s special actions.

# Summary:

We designed and implemented a neuromorphic Lanchester model that incorporates a non-linear neural intelligence function incorporating a synaptic and nonvolatile memory as well as a spiking/surge function analogous to neural firing mechanisms to the coupled set of differential equations that provides for adaptive and autonomous capability through real-time feedback control from the time dependence of the integrated ratios of the blue and red team strengths across the course of duration. We presented mathematical model equations and performed tests for several scenarios to demonstrate its effectiveness in several cases that decisively show its clear ability to autonomously adapt to changes and due to multiple special actions and events, with the net result of successfully adjusting the blue team’s trajectory to enable victory. Physically, the adjustments that enable victory may come with either economic support or military replenishment. To also consider electronic or information effects, that have in their nature aspects of uncertainty and global coverage, we also introduce in the feedback a mathematical description with the quantum mechanical master equation approach that tracks the timing of the special effects functions. The results are critical for modern power competition scenarios that involve autonomous systems.

**Acknowledgments:**

We’re grateful for the NIWC Pacific information technology and laboratory infrastructure. This research was conducted at the NIWC Pacific quantum (memory) and the Machine Learning labs. Helpful discussions with Kent Laukhuf of Data Machines Inc. are appreciated.

**Funding:** This work was supported in part by the Defense Advanced Research Program Agency (DARPA) and the Naval Information Warfare Center (NIWC) Pacific.

**Competing interests:** OMN declares US Patents (1) “Reconfigurable, tunable quantum qubit circuits with internal, nonvolatile memory”, US Patent 9,755,133 B1 and (2) “Quantum computer based method for analyzing cyber data and spectra while performing optimization based on the analysis”, US Patent US11,373,112 B2. and (3) “Synthetic neurons and networks with feedback quantum tunneling memristors”, US Patent Application 20260154542 (4) “System and method for secure information packet generation using classical and quantum neural network hardware” US Patent Application 19/725,547.

**Data and materials availability:** All data are available in the main text. Requests for additional data or questions should be made to the corresponding author.